\documentclass[%
reprint,
longbibliography,
 preprintnumbers,
 nofootinbib,
 amsmath,amssymb,
 aps,
 prl,
]{revtex4-2}
\usepackage{psfrag,slashed,cancel,array,graphicx,todonotes,hyperref}
\usepackage{subfigure}
\usepackage[utf8]{inputenc}
\usepackage{mathtools}
\usepackage{mathrsfs}
\usepackage{multirow}
\usepackage{braket}
\usepackage{bbm}
\usepackage{dsfont}
\usepackage{physics}
\usepackage{mathtools}
 \usepackage{delimset} 
\usepackage{booktabs} 
\usepackage[normalem]{ulem}
\hypersetup{pdftitle={},pdfcreator={},linkcolor=[rgb]{0.15,0.35,0.75},colorlinks=true,citecolor=[rgb]{0.675,0,0.2},urlcolor=[rgb]{0.15,0.35,0.65}}

\let\oldPhi=\Phi
\let\oldPsi=\Psi
\let\oldGamma=\Gamma
\let\oldDelta=\Delta
\let\oldSigma=\Sigma
\let\oldTheta=\Theta
\let\oldPi=\Pi
\let\oldUpsilon=\Upsilon
\renewcommand{\Phi}{\mathnormal{\oldPhi}}
\renewcommand{\Psi}{\mathnormal{\oldPsi}}
\renewcommand{\Gamma}{\mathnormal{\oldGamma}}
\renewcommand{\Sigma}{\mathnormal{\oldSigma}}
\renewcommand{\Delta}{\mathnormal{\oldDelta}}
\renewcommand{\Theta}{\mathnormal{\oldTheta}}
\renewcommand{\Pi}{\mathnormal{\oldPi}}
\renewcommand{\Upsilon}{\mathnormal{\oldUpsilon}}

\newcommand{\Rmat}{\mathrm{R}}
\newcommand{\Tmat}{\mathrm{T}}

\newcommand{\boltz}{w}
\newcommand{\qgen}[1]{\underline{\gen{#1}}}

\renewcommand{\Re}{\mathop{\mathrm{Re}}}
\renewcommand{\Im}{\mathop{\mathrm{Im}}}

\newcommand{\gen}[1]{\mathrm{#1}}

\newcommand{\Li}{\mathrm{Li}}

\makeatletter
\newlength{\apb@width}
\newcommand{\autoparbox}[2][c]{\settowidth{\apb@width}{#2}\parbox[#1]{\apb@width}{#2}}
\newcommand{\includegraphicsbox}[2][]{\autoparbox{\includegraphics[#1]{#2}}}
\makeatother

\ifx\genfrac\sdflkaj

\else

\fi
\newcommand{\sfrac}[2]{{\textstyle\frac{#1}{#2}}}
\newcommand{\half}{\sfrac{1}{2}}

\DeclareMathOperator{\idop}{\mathds{1}}

\newcommand{\alg}[1]{\mathfrak{#1}}

\newcommand{\Order}[1]{\mathcal{O}(#1)}

\makeatletter
\def\mr@ignsp#1 {\ifx\:#1\@empty\else #1\expandafter\mr@ignsp\fi}%
\newcommand{\multiref}[1]{\begingroup
\xdef\mr@no@sparg{\expandafter\mr@ignsp#1 \: }%
\def\mr@comma{}%
\@for\mr@refs:=\mr@no@sparg\do{\mr@comma\def\mr@comma{,}\ref{\mr@refs}}%
\endgroup}
\makeatother

\newcommand{\hypref}[2]{\ifx\href\asklfhas #2\else\href{#1}{#2}\fi}

\newcommand{\Tabref}[1]{Table~\multiref{#1}}
\newcommand{\Figref}[1]{Figure~\multiref{#1}}

\renewcommand{\eqref}[1]{(\multiref{#1})}

\ifx\href\asklfhas\newcommand{\href}[2]{#2}\fi

\newcommand{\ii}{\mathrm{i}}
\newcommand{\ee}{\mathrm{e}}

\makeatletter
\let\old@startsection=\@startsection
\let\oldl@section=\l@section
\renewcommand{\@startsection}[6]{\old@startsection{#1}{#2}{#3}{#4}{#5}{#6\mathversion{bold}}}
\renewcommand{\l@section}[2]{\oldl@section{\mathversion{bold}#1}{#2}}
\makeatother
\usepackage{color}

\begin{document}



\title{New Quantum Solution to the Star-Triangle Relation: 
\\
Exact Partition Function, Limiting Models and q-BFKL Hamiltonian}

\author{Gwena\"el Ferrando}
\email{gferrand@uni-bonn.de}
\author{Florian Loebbert}
\email{loebbert@uni-bonn.de}
%
%
\author{Yubing Wang}
\email{s56ywang@uni-bonn.de}
\affiliation{Bethe Center for Theoretical Physics, Universit\"at Bonn, D-53115, Germany.}

\begin{abstract}
We report a new solution to the star-triangle relation depending on a quantum parameter $q$. An associated statistical model is defined and its torus partition function is computed. Four different limits are shown to yield well-known systems: Zamolodchikov's fishnet model in $D=1$, an infinite-state limit of the chiral Potts model, the Fateev--Zamolodchikov model, and the geometric cross-ratio equations found in the mathematics literature. Finally, we employ the new star-triangle identity to define a quantum deformation of the BFKL Hamiltonian and to prove its integrability.
\end{abstract}

\maketitle



The star-triangle relation is a household name in various areas of physics.
Starting from applications to electric circuits introduced as early as 1899 \cite{kennelly1899equivalence}, its use ranges from statistical mechanics to high-energy physics or pure mathematics. Still, explicit solutions to this equation are rare and typically imply a wealth of mathematical relations, see e.g.\
\cite{%
Ashkin:1943zza,
Wannier:1945ys,
DEramo:1971hnd,
Symanzik:1972wj,
Fateev:1982wi,
Kashiwara:1986tu,
Baxter:1987eq,
Faddeev:1993pe,
Bazhanov:2010kz,
Bazhanov:2011mz,
Yamazaki:2012cp,
Chicherin:2012yn,
Kels:2013ola,
Bazhanov:2016ajm,
Yamazaki:2018xbx%
}. 
A particularly well-known instance is Symanzik's identity from 1972 \cite{Symanzik:1972wj} that stems from applications in conformal field theory:
\begin{equation}
\label{eq:StarTriangle}
\includegraphicsbox[scale=.9]{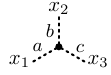}\!\!\!\!=
\!\!\int\!\!  \frac{\dd^D x_0}{x_{10}^{2a}x_{20}^{2b}x_{30}^{2c}}
=
 \frac{X_{abc}}{x_{12}^{2\tilde c}x_{23}^{2\tilde a}x_{31}^{2\tilde b}}
 =\!\!\!\! \includegraphicsbox[scale=.9]{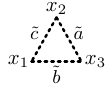}.
\end{equation}
Here, $x_{jk} = x_j - x_k$ and the spacetime propagator $x_{10}^{-2a}$ is the $D$-dimensional distance between $x_0$ and $x_1$ raised to a generic power $2a$. Moreover, we set $\tilde a=D/2-a$ and the normalisation constant is given by a ratio of gamma-functions: $X_{abc}=\pi^{D/2}{\Gamma_{\tilde a}\Gamma_{\tilde b}\Gamma_{\tilde c}}/{\Gamma_{a}\Gamma_{b}\Gamma_{c}}$, where we employ the shorthand $\Gamma_a\equiv\Gamma(a)$. The above relation has found numerous applications and provides the basis for Zamolodchikov's fishnet model of 1980~\cite{Zamolodchikov:1980mb}.

In this letter we introduce a quantum deformation of Symanzik's identity \eqref{eq:StarTriangle} in $D=1$ and solve the associated statistical system. The deformation is based on Boltzmann weights given by a q-deformation of the propagator combined with Jackson integration and external kinematics on a quantum lattice. Four different limits of this new system are investigated which demonstrate its rich connections to known models. In particular, we evaluate two different classical limits ($q\to 1$) and two different root-of-unity limits ($q\to \exp(\ii\pi/N)$) of the model's quantum parameter. The resulting limit-systems are summarised in the below \Tabref{tab:LimitOverview}.

Moreover, we employ the given star-triangle relation to define an R-matrix whose logarithmic derivative gives a quantum deformation of the Balitsky–Fadin–Kuraev–Lipatov (BFKL) Hamiltonian that is well known for its appearance in the high-energy scattering of hadrons in QCD~\cite{Kuraev:1977fs,Balitsky:1978ic,Mikhailov:1997zh}.
We note that our q-deformed star-triangle identity can be understood as an example in a class of quantum-deformed Feynman integrals with Boltzmann weights corresponding to deformed propagators; further details are provided in~\cite{QDefPaper}.


\section{Lattice Statistical Model}

We define a two-dimensional lattice model with spins $(\sigma,m)\in\{-1;1\}\times\mathbb{Z}$ taking infinitely many discrete values. It will be convenient to also use the notation $x = \sigma q^{2m}$ in the following. The Boltzmann weight with parameter $a$ is given by
\begin{equation}\label{Boltzmannweights}
	w_a(x,y) = \frac{(q^{1+2a} \sfrac{x}{y};q^2)_{\infty}}{q^{4an}\, (q^{1-2a} \sfrac{x}{y};q^2)_{\infty}} \, ,
\end{equation}
where $y=\tau q^{2n}$, and for $|q|<1$ the q-Pochhammer symbol and q-gamma function are defined by
\begin{equation}
	(\alpha;q)_\infty = \prod_{k=0}^{+\infty}(1-\alpha q^k)\, ,\quad \Gamma^q_a = (1-q)^{1-a}\frac{(q;q)_\infty}{(q^a;q)_\infty}\, .
\end{equation}
\begin{figure}
\begin{center}
\includegraphics[scale=1]{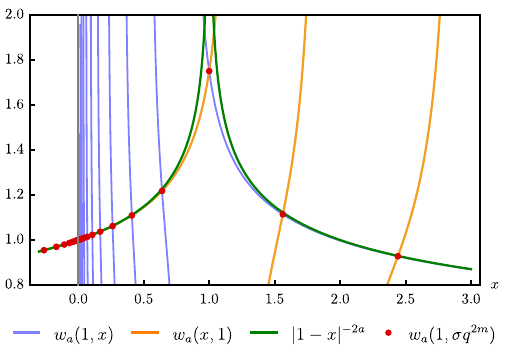}
\caption{Plot of the undeformed propagator (green) and q-deformed propagators (blue/orange) $w_a$ for $a=0.1$ and $q=0.8$. The red dots correspond to values on the $q^2$-lattice: these are exactly the points $x$ for which $w_a(1,x) = w_a(x,1)$. When $x<0$, the difference between all three curves is too small to be visible on this plot.}
\label{fig:plotprop}
\end{center}
\end{figure}%
All non-integer powers of $q$, such as $q^{a}$, are defined using the principal branch of the logarithm. The function \eqref{Boltzmannweights} already appeared in \cite{Bernard:1989jq} as a two-point correlator in a q-deformed CFT, and it was also used in \cite{Karakhanyan:2001wr,Derkachov:2007gr} as a q-deformed propagator. However, these references considered it for arbitrary real arguments $x$ and $y$, whereas we restrict them to the lattice. This restriction ensures that our Boltzmann weight is positive for $0<q<1$ and $0<a<1/2$, and symmetric, $w_a(x,y)= w_a(y,x)$, as exemplified in \Figref{fig:plotprop}, where we also plot its classical limit, which is the usual propagator $|x-y|^{-2a}$. 

The integration measure is set to
\begin{equation}\label{intmeasure}
	S(x) = \frac{(1-q^4)}{2\Gamma^{q^4}_{1/2}} \sigma x \, ,
	\qquad x=\sigma q^{2m},
\end{equation}
\begin{table*}[t]
\renewcommand{\arraystretch}{1.4}
\begin{ruledtabular}
\begin{tabular}{l|ccc}
Limit& Integration& Boltzmann weight & $C_\bigtriangleup^\star$  \\
\hline
$q$ generic &$\int\limits_{-\infty}^{+\infty} \frac{\dd_{q^2}x}{2\Gamma^{q^2}_{1/2}/(1+q)}$
& $\frac{(q^{1+2a} \sfrac{x}{y};q^2)_{\infty}}{q^{4a m_y}\, (q^{1-2a} \sfrac{x}{y};q^2)_{\infty}}$&$\frac{\Gamma_{\tilde a_1}^{q^4}\Gamma_{\tilde a_2}^{q^4}\Gamma_{\tilde a_3}^{q^4}}{\Gamma_{a_1}^{q^4}\Gamma_{a_2}^{q^4}\Gamma_{a_3}^{q^4}}$
\\
$q\to 1^-,\; x_j \,\text{fixed}$ (1D fishnet)   & $\int\limits_{-\infty}^{+\infty} \frac{\dd x}{\sqrt{\pi}}$ & $\abs{x-y}^{2a}$ & $\frac{\Gamma_{\tilde a_1}\Gamma_{\tilde a_2}\Gamma_{\tilde a_3}}{\Gamma_{a_1}\Gamma_{a_2}\Gamma_{a_3}}$
\\
$q\to 1^-,\; m_j \,\text{fixed}$ (large-$N$ Potts)  & $\sum\limits_{m\in\mathbb{Z}}$ & $\frac{\Gamma_{1/2-a+m_x-m_y}}{\Gamma_{1/2+a+m_x-m_y}}$ & $\frac{\Gamma_{\tilde a_1}\Gamma_{\tilde a_2}\Gamma_{\tilde a_3}}{\Gamma_{a_1}\Gamma_{a_2}\Gamma_{a_3}}$
\\
$q\to \ee^{\ii\frac{\pi}{N}},\; x_j \,\text{fixed}$ (cross-ratio equations) & $-$ & $\exp(A_{a}(x,y))$ & 1
\\
$q\to \ee^{\ii\frac{\pi}{N}},\; m_j \,\text{fixed}$ (Fateev--Zamolodchikov)   & $\sum\limits_{m=1}^N$ & $\prod\limits_{k=1}^{|m_x-m_y|}\frac{\sin(\frac{\pi}{N}(k-\frac{1}{2}-a))}{\sin(\frac{\pi}{N}(k-\frac{1}{2}+a))}$ & $\sqrt{N} \prod\limits_{j=1}^{3}\prod\limits_{k=1}^{\lfloor N/2\rfloor} \frac{\sin(\frac{\pi}{N}(k-a_j))}{\sin(\frac{\pi}{N}(k-\tilde a_j))}$
\end{tabular}
\end{ruledtabular}
\caption{The new star-triangle relation and its four different limits. Here $\tilde a=1/2-a$, $x_j=\sigma_j q^{2m_j}$, and $A_{a}(x,y)$ is given in~\protect\eqref{eq:Adilog}.
\label{tab:LimitOverview}
}
\end{table*}%
such that the sum over spins is essentially the Jackson $q^2$-integral
\begin{equation}
	\sum_{x\in\pm q^{2\mathbb{Z}}} S(x) \phi(x) = \int_{-\infty}^{+\infty}\phi(x)\, \frac{\dd_{q^2} x}{n_{q^2}}\, ,
\end{equation}
where $n_q = 2\Gamma^{q^2}_{1/2}/(1+q)$ is included into the measure for convenience. 
Using these ingredients, the new star-triangle relation
\begin{align}
	&\includegraphicsbox[scale=.9]{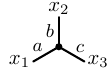}
	=\sum_{z\in \pm q^{2\mathbb{Z}}} S(z) \prod_{i=1}^3 w_{a_i}(z,x_i) 
		\label{eq:LetterStarTriangleRelation}\\
	&= \prod_{i=1}^3 \frac{\Gamma^{q^4}_{\tilde{a}_i}}{\Gamma^{q^4}_{a_i}} w_{\tilde{a}_1}(x_2,x_3) w_{\tilde{a}_2}(x_3,x_1) w_{\tilde{a}_3}(x_1,x_2)
	 \includegraphicsbox[scale=.9]{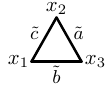} \nonumber
\end{align}
holds, provided that $a_1+a_2+a_3 = 1$, $\tilde{a}_i = 1/2-a_i$ and all three external points $x_i=\sigma_i  q^{2m_i}$ belong to the $q^2$-lattice. A proof of this star-triangle relation, based on invariance under the quantum deformed conformal symmetry in one dimension, is given in the Supplemental Material. Further identities for the Boltzmann weights are given in the Appendix.

One can define the statistical model on an arbitrary Baxter lattice \cite{Baxter:1978xr}, but for simplicity we only consider the case of a periodic square lattice with $M$ horizontal lines, and $N$ vertical ones. The partition function reads
\begin{equation}
	\mathcal{Z}_{M,N}(a) =\!\! \sum_{\{x_i\}} \prod_{i\in V} S(x_i) \prod_{\mathclap{\substack{ (ij)\in E_h\\ (kl)\in E_v}}} w_a(x_i,x_j) 
	w_{\tilde{a}}(x_k,x_l)\, ,
\end{equation}
where $V$ is the set of vertices of the lattice, whereas $E_h$ and $E_v$ denote the sets of horizontal and vertical edges, respectively. Then, we take the thermodynamic limit and define
\begin{equation}
	\kappa(a) = \lim_{M,N\to +\infty} (\mathcal{Z}_{M,N}(a))^{\frac{1}{MN}}\, .
\end{equation}
Standard arguments \cite{Stroganov:1979et,Baxter:1982xp,Kade:2023xet}---using the properties of the weights written above---show that $\kappa$ solves the following functional equations:
\begin{equation}
	\kappa(a) \kappa(-a) = \frac{\Gamma^{q^4}_{a} \Gamma^{q^4}_{-a}}{\Gamma^{q^4}_{1/2+a} \Gamma^{q^4}_{1/2-a}}\, ,\qquad \kappa(a) = \kappa(\tilde{a})\, .
\end{equation}
The solution with appropriate analyticity properties is 
\begin{equation}
	\kappa(a) = \frac{\Gamma^{q^4}_{a} \Gamma^{q^4}_{\tilde{a}}}{(\Gamma^{q^4}_{1/2})^2} \left[\prod_{k=1}^{+\infty} \frac{\Gamma^{q^4}_{k+a} \Gamma^{q^4}_{k+1/2-a} \Gamma^{q^4}_{k-1/2}}{\Gamma^{q^4}_{k-a} \Gamma^{q^4}_{k-1/2+a} \Gamma^{q^4}_{k+1/2}} \right]^2.
\end{equation}
In the limit $q\to 1$, we recover Zamolodchikov's result in one dimension~\cite{Zamolodchikov:1980mb} (once we take into account the difference in normalisation of the weights).


\section{Limiting Vertex Models}

The four limits of the star-triangle relation \eqref{eq:LetterStarTriangleRelation} that we will obtain all have the form
\begin{multline}
	\sum_z S(z) \prod_{i=1}^3 \boltz_{a_i}(z,x_i)\\
	=C_\bigtriangleup^\star \,\boltz_{\tilde{a}_1}(x_2,x_3) \boltz_{\tilde{a}_2}(x_3,x_1) \boltz_{\tilde{a}_3}(x_1,x_2)\, .
	\label{eq:LimitStarTriangle}
\end{multline}
The different types of integration $\Sigma_z$, Boltzmann weights $\boltz$ and coefficients $C_\bigtriangleup^\star$ are compared in \Tabref{tab:LimitOverview}.
In particular, we evaluate the classical $q\to 1^-$ limit and the root-of-unity $q\to \exp(\ii{\pi}/{N})$ limit, each in two variants with either $x_i$ or $m_i$ kept fixed, where $x_i = \sigma_i q^{2m_i}$.


\paragraph{Classical Limit (1D Fishnet).}
Let us first describe the classical limits $q\to 1^-$ of this star-triangle relation.
In the simplest case, we keep the external points $x_i$ fixed, then the Boltzmann weight tends to the classical propagator and the star-triangle relation becomes the usual one-dimensional relation \eqref{eq:StarTriangle} for $D=1$.%
\footnote{To be precise, since the points $x_i$ must lie on the $q^2$-lattice, we assume that there is some $q_*$ such that $x_i = \sigma_i q_*^{2m_i}$ for some integers $m_i$. Then let $q_n = q_*^{1/n}$ for $n\in\mathbb{N}^*$. The external points are also on the $q^2_n$-lattice hence the star-triangle relation holds for $q=q_n$, and one can take the limit $n\to +\infty$.}

\paragraph{\unboldmath Classical Limit (large-$N$ Potts).}
Another interesting limit is to take again  $q\to 1^-$ but to now keep the integers $m_i$ fixed. Then the relevant asymptotic behaviour of the weight $w_a(\sigma_0 q^{2m_0},\sigma_i q^{2m_i})$ is
\begin{align}
	w_a &\sim (2\hbar)^{-2a} \frac{\Gamma_{1/2-a+m_{0i}}}{\Gamma_{1/2+a+m_{0i}}}\, ,&&\text{if }\sigma_0 = \sigma_i\,,
	\\
	w_a &\sim 2^{-2a}\, ,&& \text{if }\sigma_0 = -\sigma_i\, .
\end{align}
Assuming first that $\sigma_1=\sigma_2=\sigma_3$, we note that the right-hand side of the star-triangle relation scales as $\order{\hbar^{-1}}$. On the left-hand side, only the integral over $[0;\sigma_i\infty[$ diverges, thus we obtain the relation described by \eqref{eq:LimitStarTriangle} with the ingredients from the third row of \Tabref{tab:LimitOverview}. This equation first appeared in \cite{Au-Yang:1999kid} as an $N\to \infty$ limit of the star-triangle relation for the $N$-state, chiral Potts model.
If the signs are not all equal, say $\sigma_1 = \sigma_2 = -\sigma_3$, then the right-hand side scales as $\order{\hbar^{2a_3-1}}$. At this order, only the integral over $[0;\sigma_1\infty[$ contributes on the left-hand side, and the resulting equality is nothing but the $|m_3|\to \infty$ version of the star-triangle relation, namely the (non-conformal) chain relation.

\paragraph{Root-of-Unity Limit (Cross-ratio equations).}

In \cite{Bazhanov:2007mh,Bazhanov:2007vg} 
it was shown that the quasi-classical limit of the Faddeev--Volkov model leads to geometric equations, in particular to the so-called \emph{cross-ratio equations} and identities for hyperbolic volumes (see also \cite{Bazhanov:2016ajm} for a generalisation to other models). A similar limit can be obtained from the model proposed here if we take $q\to \exp(\ii{\pi}/{N})$ keeping $x_j$ fixed. 
Setting $q=\exp(\ii\pi/N-\hbar)$ and evaluating the Boltzmann weight and integration measure for small $\hbar$, one finds 
\begin{align}
    \sum_{z\in \pm q^{2\mathbb{Z}}}&n_{q^2} S(z)
     \prod_{i=1}^m w^{+}_{a_i}(z,x_i)=\frac{1-e^{\frac{2\pi \ii}{N}-2\hbar}}{2\hbar N }\prod_{i=1}^m |x_i|^{-2a_i}
\nonumber
    \\    
    &\times \sum_{s=0}^{N-1}\sum_{l\in\mathbb{Z}}e^{\frac{2\pi \ii s(l+1)}{N}}\int_{-\infty}^{+\infty}\mathrm{d}z \,e^{\frac{\ii S_{l,m}(z)}{\hbar}+\Order{\hbar^0}}\,,    \label{eq:actionint}
\end{align}
with  $S_{l,m}(z)$ and the derivation given in the Supplemental Material.
Note that for $m=3$ this is the left-hand side of the star-triangle relation~\eqref{eq:LetterStarTriangleRelation}.
For $\hbar \to 0$ the integral in \eqref{eq:actionint} is dominated by the stationary point of $S_{l,m}$.
For  $N$ even, with parameters obeying $0<a_i<1/2$ and  $\sum_{i=1}^m a_i=1$, this requires $l=-1$ and
\begin{equation}
     \prod_{j=1}^m \frac{z^N+x_j^N e^{-2\ii \pi a_j}}{z^N +x_j^N e^{+2\pi \ii a_j}}=1\,.
\label{eq:Bethe}
\end{equation}
 These are the cross-ratio equations of \cite{bobenko2002integrable} as discussed in relation to the Faddeev--Volkov model in \cite{Bazhanov:2007mh,Bazhanov:2007vg}.
A similar expression is obtained for odd $N$ in the Supplemental Material.
Finally, consider the star-triangle equation with $m=3$ and even $N$. After performing the stationary point integration, at leading order we get
\begin{equation}
	\prod_{j=1}^3 e^{A_{a_j}(z,x_j)}=e^{A_{\tilde a_3}(x_1,x_2)+A_{\tilde a_1}(x_2,x_3)+A_{\tilde a_2}(x_3,x_1)}\,,
\end{equation}
where 
\begin{equation}\label{eq:Adilog}
    A_a(x,y) = \Li_2\big(-e^{2\ii\pi a}\sfrac{x^N}{y^N}\big)-\Im\Li_2(-e^{2\ii\pi a})+\pi a\ln\big|\sfrac{x}{y}\big|^N\,,
\end{equation}
and $z$ is the solution of \eqref{eq:Bethe}. Note that this equation has an interesting geometric interpretation involving volumes of polyhedra~\cite{Bazhanov:2007mh,Bazhanov:2007vg}.

\paragraph{Root-of-Unity Limit (Fateev--Zamolodchikov).}

As for the classical limit, there is an alternative root-of-unity limit where $q\to\exp(2\ii\pi/N)$ and the integers $m_i$ are held fixed in $x_i = \sigma_i q^{2m_i}$. In this limit and up to a rescaling, our Boltzmann weights for arguments of the same sign reduce to the weights of the Fateev--Zamolodchikov (FZ) model \cite{Fateev:1982wi}, we have
\begin{equation}
	\frac{(q^{1-2a};q^2)_\infty}{(q^{1+2a};q^2)_\infty} w_a(\sigma q^{2m},\sigma q^{2n}) \sim \ee^{-\frac{2\ii\pi a(m+n)}{N}} w^{\text{FZ}}_{N,a}(m-n)\, ,
\end{equation}
where
\begin{equation}\label{FZweights}
	w^{\text{FZ}}_{N,a}(m) = \prod\limits_{k=1}^{|m|}\frac{\sin(\frac{\pi}{N}(k-\frac{1}{2}-a))}{\sin(\frac{\pi}{N}(k-\frac{1}{2}+a))}\, .
\end{equation}
We also show in the Supplemental Material that the whole equation \eqref{eq:LetterStarTriangleRelation} is equivalent in this limit to the star-triangle relation of the Fateev--Zamolodchikov model, described in the last row of \Tabref{tab:LimitOverview}.

\section{R-Matrix and $\mathrm{q}$-BFKL Spin Chain}

In this section we define a spin chain with $\mathrm{U}_q[\mathfrak{sl}_2]$ symmetry whose integrability follows from the star-triangle relation~\eqref{star-triangle_pm}. The Hamiltonian of this model is shown to be a quantum deformation of the BFKL Hamiltonian~\cite{Kuraev:1977fs,Balitsky:1978ic,Mikhailov:1997zh}.
As opposed to earlier works, here we assume the kinematical variables to lie on a quantum lattice, which underlies the validity of our star triangle relation.

Given the star-triangle relation \eqref{star-triangle_pm}, we can introduce two R-matrices as squares formed by four q-deformed propagators, see \cite{Baxter:1987eq,Derkachov:2001yn,Kirch:2004mk} for the undeformed case:%
\footnote{Note that the corners of the R-matrix are not integrated over.}
\begin{align}\label{eq:Rmat}
	\Rmat^\sigma_u\big(&\substack{x_1,x_2\\ y_1,y_2}\big) = A^\sigma_{\tilde{b}} A^\sigma_{\tilde{d}} \includegraphicsbox{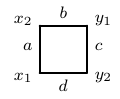} 	\\
	&= A^\sigma_{\tilde{b}} A^\sigma_{\tilde{d}}\, w^\sigma_{a}(x_1,x_2) w^\sigma_{b}(y_1,x_2) w^\sigma_{c}(y_1,y_2) w^\sigma_d(x_1,y_2)\, ,\nonumber
\end{align}
where $\sigma\in\{+,-\}$ and the propagator parameters take values
\begin{align}
	a&= -u+\sfrac{\Delta_1+\Delta_2-1}{2}\, ,
	&
	b&= u+\sfrac{1+\Delta_2-\Delta_1}{2}\, ,
\nonumber\\
	c&= -u + \sfrac{1-\Delta_1-\Delta_2}{2}\, ,
	&
	d&= u+\sfrac{1+\Delta_1-\Delta_2}{2}\, .
	\label{eq:RmatParam}
\end{align}
Here we rely on a slight generalisation of our star-triangle relation in order to define a non-compact $\mathrm{U}_q[\mathfrak{sl}_2]$ spin chain model that properly deforms the $\mathfrak{sl}_2(\mathbb{R})$ chain studied in~\cite{Kirch:2004mk}. In particular, we have renamed the weight \eqref{Boltzmannweights} into $w_a^+ = w_a$ and introduced
\begin{equation}
	w^-_a(x,y) = \frac{\sigma_y\,(q^{2a} \sfrac{x}{y};q^2)_{\infty}}{q^{2a(1+2m_y)}\, (q^{-2a} \sfrac{x}{y};q^2)_{\infty}} \, ,
\end{equation}
for $(x,y)=(\sigma_x q^{2m_x},\sigma_y q^{2m_y})$ as before.%
\footnote{If we extend the definition \eqref{Boltzmannweights} of $w^+_a(x,y)$ to $(x,y)\in(\mathbb{R}^*)^2$, then we may write $\sigma_y w^+_a(x,qy)$ instead of $w^-_a(x,y)$. For clarity, we prefer to introduce this second function.}
In the classical limit,
$\lim_{q\to 1} w^-_a(x,y) = \operatorname{sign}(y-x) |x-y|^{-2a}$.
Then, the generalised star-triangle relation
\begin{multline}\label{star-triangle_pm}
	\int w_{a_1}^+(x_0,x_1) w_{a_2}^\pm(x_0,x_2) w_{a_3}^\pm(x_0,x_3)\, \frac{\dd_{q^2} x_0}{n_{q^2}}\\
	= A^+_{a_1} A^\pm_{a_2} A^\pm_{a_3} w^+_{\tilde{a}_1}(x_3,x_2) w^\pm_{\tilde{a}_2}(x_1,x_3) w^\pm_{\tilde{a}_3}(x_1,x_2)\, ,
\end{multline}
holds for $a_1+a_2+a_3 = 1$ as usual, and we stress that the number of $w^-$ on either side of the equation is even. We also introduced the functions
	$A^+_a = {\Gamma^{q^4}_{\tilde{a}}}/{\Gamma^{q^4}_a}$ and $A^-_a = {\Gamma^{q^4}_{1/2+\tilde{a}}}/{\Gamma^{q^4}_{1/2+a}}$.

We note that the kernels \eqref{eq:Rmat}, which can be viewed as q-deformed Feynman graphs \cite{QDefPaper}, are invariant under the action of $\mathrm{U}_q(\widehat{\alg{sl}_2})$, namely
\begin{equation}\label{eq:RmatSymState}
	{\qgen{J}}^{\sigma} \,\Rmat^{\sigma}_u=0\, ,
\end{equation}
with the four-site coproduct for $\qgen{J}^{\sigma}$, as explained in the Supplemental Material. The parameters \eqref{eq:RmatParam} precisely satisfy the generic loop constraint required for Yangian invariance in the $q\to 1$ limit \cite{Loebbert:2025abz}.

The above functions $\Rmat^\sigma_u$ given in \eqref{eq:Rmat} define integration kernels that can also be interpreted as $2\to 2$ scattering operators acting on a function $\psi$ of two points via
\begin{equation}
	[\Rmat^\sigma_{12}(u) \psi](x_1,x_2)= \!\!\int\!\! \Rmat^\sigma_u\big(\substack{x_1,x_2\\ y_1,y_2})\psi(y_1,y_2) \frac{\dd_{q^2}y_1\dd_{q^2}y_2}{n^2_{q^2}}\, .
\end{equation}
The normalisation has been chosen such that in this operatorial form we have
$
	\Rmat^+_{12}(0) = \mathbb{P}_{12}$ when $\Delta_1 = \Delta_2\, ,
$
where $\mathbb{P}_{12}$ permutes the two spins, and the inversion relation $\Rmat^\sigma_{12}(u) \Rmat^\sigma_{12}(-u) = \idop$ holds.
for all $\Delta_1,\Delta_2$. The $\mathrm{U}_q(\widehat{\alg{sl}_2})$-invariance of the kernel \eqref{eq:RmatSymState} can be rewritten as
	$\qgen{J}^{\sigma} \Rmat^{\sigma}_{12}(u)= \Rmat^{\sigma}_{12}(u)\qgen{J}^{\sigma}_\text{op}$,
where now $\qgen{J}^{\sigma}$ denotes the two-site coproduct and $\qgen{J}^{\sigma}_\text{op}$ is the opposite coproduct, see the Supplemental Material.
Moreover, these R-matrices obey the quantum Yang--Baxter equation
\begin{equation}
	\Rmat^\sigma_{12}(u) \Rmat^\sigma_{13}(u+v) \Rmat^+_{23}(v) = \Rmat^+_{23}(v) \Rmat^\sigma_{13}(u+v) \Rmat^\sigma_{12}(u)\, ,
\end{equation}
as can be shown via a diagrammatic proof using the star-triangle relation \cite{Baxter:1987eq,Derkachov:2001yn,Kirch:2004mk}:
\begin{equation}
\includegraphicsbox[scale=.6]{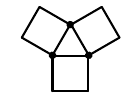}
=
\includegraphicsbox[scale=.6]{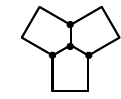}
=
\includegraphicsbox[scale=.6]{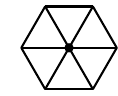}
\quad
=
\includegraphicsbox[scale=.6]{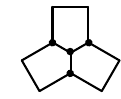}
=
\includegraphicsbox[scale=.6]{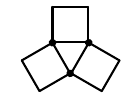}
\label{eq:graphicalYBE}
\end{equation}
Here, starting from the very left or very right hand side, which represent the left- and right-hand sides of the Yang--Baxter equation, respectively, one can move towards the hexagon in the middle by application of the star-triangle relation (first to one triangle, then to three stars in the second step).

Next, we introduce the transfer matrices 
\begin{equation}
	\Tmat^\sigma_{\Delta_0}(u) = \Tr_0(\Rmat^\sigma_{01}(u)\cdots \Rmat^\sigma_{0L}(u))\, ,
\end{equation}
where we chose $\Delta_1 = \dots = \Delta_L = \Delta$, but $\Delta_0$ remains arbitrary. Thanks to the Yang--Baxter equation, the transfer matrices form a commuting family of operators
\begin{equation}
	[\Tmat^\sigma_{\Delta_0}(u), \Tmat^\sigma_{\Delta_{0'}}(v)] = [\Tmat^+_{\Delta_0}(u), \Tmat^-_{\Delta_{0'}}(v)] = 0\, .
\end{equation}
In particular, this family contains the q-deformed BFKL Hamiltonian
\begin{equation}
	\mathrm{H}_q = \Tmat^+_\Delta(0)^{-1} (\Tmat^+_\Delta)'(0) = \sum_{i=1}^{L-1} \mathrm{H}_{q,ii+1} + \mathrm{H}_{q,1L}\, ,
	\label{eq:Hq}
\end{equation}
where $\mathrm{H}_{q,ij}$ acts only on sites $i$ and $j$. The explicit action of the density $\mathrm{H}_{q,12}=\mathbb{P}_{12}(\Rmat^{+}_{12})'(0)$ is given in the Appendix.

The symmetry properties \eqref{eq:RmatSymState} of the R-matrix $\Rmat^+$ ensure that $\mathrm{H}_{q,12}$ is exactly Mikhailov's q-deformed BFKL Hamiltonian density \cite{Mikhailov:1997zh} up to a constant shift:
\begin{equation}
    \mathrm{H}_{q,12}=h_q(\mathrm{S})+\mathbb{P}_{12}h_q(\mathrm{S})\mathbb{P}_{12}\, .
\end{equation}
Here we have introduced
\begin{equation}
    h_q(\mathrm{S})=\psi_{q^2}(\mathrm{S}+1)+\psi_{q^2}(-\mathrm{S})\, ,
    \qquad
    \psi_q(x)=\frac{\mathrm{d}\ln\Gamma^q_x}{\mathrm{d}x}\, ,
\end{equation}
where $\mathrm{S}$ denotes the total spin operator defined through the two-site quadratic Casimir
\begin{equation}
	\mathrm{C}_{12} = -\brk*{\sfrac{q^{\mathrm{S}+{1}/{2}}-q^{-\mathrm{S}-{1}/{2}}}{q-q^{-1}}}^2\, ,
\end{equation}
whose explicit form as a q-difference operator is given in the Supplemental Material.

\section{Conclusions}

Despite its simplicity, to our knowledge the solution \eqref{eq:LetterStarTriangleRelation} of the star-triangle relation has not appeared elsewhere in the literature. Compared to most other models, an important feature is the external kinematics on the quantum lattice which guarantees its validity. For instance this allows us to relate the Yang--Baxter equation for the R-matrix of the q-BFKL model to the star triangle relation via the simple graphical argument~\eqref{eq:graphicalYBE}. Note that another star-triangle solution with external kinematics on a positive quantum lattice is the Bazhanov--Kels--Sergeev model of~\cite{Bazhanov:2016ajm}.
We have demonstrated the rich web of connections to known statistical models and employed integrability to obtain the exact torus partition function. The emergence of geometric relations obtained in one of our root-of-unity limits is expected to be just the tip of an iceberg of mathematical implications. To give another example, the model presented here is based on a single copy of $\mathrm{U}_q[\alg{sl}_2]$ and resembles a `square root' of the Faddeev--Volkov solution \cite{Faddeev:1993pe} of the star-triangle relation, which relates to the modular double of $\mathrm{U}_q[\alg{sl}_2]\otimes \mathrm{U}_{\tilde q}[\alg{sl}_2]$.  It will be interesting to further investigate the modular properties of our model as well as its relation to quantum dilogarithms.
We also expect rich applications to q-deformed Feynman integrals \cite{QDefPaper} and quantum generalisations of the fishnet conformal field theories \cite{Gurdogan:2015csr,Kazakov:2018qbr} based on Zamolodchikov's model~\cite{Zamolodchikov:1980mb}.


\begin{acknowledgments}
\emph{Acknowledgements:}  
We are grateful to Vladimir Bazhanov, Sergey Derkachov and Moritz Kade for helpful comments concerning our star-triangle relation. Moreover, we thank Albrecht Klemm and Hartmut Monien for pointing out interesting mathematics literature related to this work.
The work of GF and FL is funded by the Deutsche Forschungsgemeinschaft (DFG, German Research Foundation) -- Projektnummer 508889767.
\end{acknowledgments}


\paragraph*{AI use disclosure.}
We have employed ChatGPT 6.3 Astra as well as KIWIS NRW based on ChatGPT 5.6 Sol for verification of various results, for learning about the bibliography and different concepts of q-calculus.


\bibliography{QDefFeynInts.bib} 

\section{Appendix}

In this appendix we collect a few more details concerning the Boltzmann weights and the quantum BFKL Hamiltonian.

\subsection{Identities for Boltzmann weights}

The following properties are verified:
\begin{align}
	\lim_{a\to 1/2} \frac{w_{a}(x,y)}{\Gamma^{q^4}_{\tilde{a}}} &= \frac{\delta_{x,y}}{\Gamma^{q^4}_{1/2} S(x)}\, ,
	\\
	w_{-a} w_a &= w_0 = 1\, ,
\end{align}
as well as the (conformal) chain relation
\begin{equation}
	\sum_{z\in \pm q^{2\mathbb{Z}}}\!\!\! S(z) w_{\frac{1}{2}+a}(x,z) w_{\frac{1}{2}-a}(z,y) = \frac{\Gamma^{q^4}_{-a} \Gamma^{q^4}_{a}}{\Gamma^{q^4}_{\!\frac{1}{2}+a} \Gamma^{q^4}_{\!\frac{1}{2}-a}}\frac{\delta_{x,y}}{S(x)}\, .
\end{equation}


\subsection{Quantum BFKL Hamiltonian}

Here we give the density of the q-BFKL Hamiltonian~\eqref{eq:Hq}: 
\begin{align}
	[\mathrm{H}_{q,12}\psi](x_1,x_2) = F&(x_1,x_2)\psi(x_1,x_2)\\
	+ w_{\Delta-1/2}(x_1,x_2) \bigg[&\int_{-\infty}^{+\infty} G(x_1,x_2,y)\psi(y,x_2)\, \frac{\dd_{q^2} y}{n_{q^2}}\nonumber \\
	+&\int_{-\infty}^{+\infty} G(x_2,x_1,y)\psi(x_1,y)\, \frac{\dd_{q^2} y}{n_{q^2}}\bigg]\, ,\nonumber
\end{align}
with the auxiliary functions
\begin{align}
	F(x_1,x_2) =& \ln q^4\bigg[m_1-m_2-\sfrac{1}{2}-\frac{\ln(1-q^4)}{\ln q}\\
	&+\sum_{k=0}^{+\infty}\frac{q^{2\Delta+2k}x_2}{x_1-q^{2\Delta+2k}x_2} + \frac{q^{2-2\Delta+2k}x_2}{x_1-q^{2-2\Delta+2k}x_2}\bigg]\,,\nonumber
\end{align}
and $G$ such that $G(x_1,x_2,x_1) = 0$ and
\begin{equation}
	G(x_1,x_2,y) = \frac{ \ln q^4\Gamma_{1/2}^{q^4} }{(1-q^4)}\; \frac{w_{1/2-\Delta}(x_2,y)}{|x_1-y|}\, ,\quad x_1\neq y\, ,
\end{equation}
where we assumed $0<q<1$ to be able to write $|x_1-y|$ instead of $\pm \sigma_y(y-x_1)$.



\clearpage
\onecolumngrid
\setcounter{page}{1}
\renewcommand{\thepage}{S\arabic{page}}
\renewcommand{\theequation}{S\arabic{equation}}
\renewcommand{\thefigure}{S\arabic{figure}}
\renewcommand{\thetable}{S\arabic{table}}
\setcounter{equation}{0}
\setcounter{figure}{0}
\setcounter{table}{0}

\begin{center}
  {\large\bfseries Supplemental Material for\\
  ``New Quantum Solution to the Star-Triangle Relation: \\
Exact Partition Function, Limiting Models and q-BFKL Hamiltonian''}
\end{center}

\section{Representation of $\mathrm{U}_q(\widehat{\mathfrak{sl}_2})$}

The quantum affine algebra $\mathrm{U}_q(\widehat{\mathfrak{sl}_2})$ has generators $\{q^{\pm 2\qgen{D}},\qgen{P},\qgen{K},q^{\pm 2\qgen{d}},\qgen{p},\qgen{k}\}$ that satisfy the following relations:
\begin{align}\label{commrel}
	q^{2\qgen{D}} \qgen{P} q^{-2\qgen{D}} = q^2\qgen{P}\,, \qquad q^{2\qgen{D}} \qgen{K} q^{-2\qgen{D}} &= q^{-2}\qgen{K}\,, \qquad \comm{\qgen{P}}{\qgen{K}} = \frac{q^{2\qgen{D}}-q^{-2\qgen{D}}}{q-q^{-1}}\, ,\\
	q^{2\qgen{d}} \qgen{p} q^{-2\qgen{d}} = q^{-2}\qgen{p}\,, \qquad q^{2\qgen{d}} \qgen{k} q^{-2\qgen{d}} &= q^2\qgen{k}\,, \qquad \comm{\qgen{p}}{\qgen{k}} = \frac{q^{-2\qgen{d}}-q^{2\qgen{d}}}{q-q^{-1}}\,,\\
	q^{2\qgen{D}} \qgen{p} q^{-2\qgen{D}} = q^2\qgen{p}\,, \quad q^{2\qgen{D}} \qgen{k} q^{-2\qgen{D}} = q^{-2}\qgen{k},\quad &q^{2\qgen{d}} \qgen{P} q^{-2\qgen{d}} = q^{-2}\qgen{P}\,, \quad q^{2\qgen{d}} \qgen{K} q^{-2\qgen{d}} = q^2\qgen{K}\,,
\end{align}
and the commutators
\begin{equation}
	\comm{\qgen{P}}{\qgen{p}} = \comm{\qgen{K}}{\qgen{k}} = \comm{q^{2\qgen{D}}}{q^{2\qgen{d}}} = 0\, .
\end{equation}
There are four more quartic relations that we will not need. This $q$-deformed algebra is a Hopf algebra with coproduct 
\begin{align}\label{coproductPKD}
	\Delta(\qgen{P}) = \qgen{P}\otimes q^{2\qgen{D}} + \idop\otimes \qgen{P}\, ,\qquad
	\Delta(\qgen{K}) &= \qgen{K}\otimes \idop + q^{-2\qgen{D}}\otimes \qgen{K}\,  ,\qquad
	\Delta(q^{2\qgen{D}}) = q^{2\qgen{D}}\otimes q^{2\qgen{D}}\, ,\\
	\Delta(\qgen{p}) = \qgen{p} \otimes \idop + q^{-2\qgen{d}}\otimes \qgen{p}\, ,\qquad \Delta(\qgen{k}) &= \qgen{k}\otimes q^{2\qgen{d}}+ \idop\otimes \qgen{k}\, ,\qquad \Delta(q^{2\qgen{d}}) = q^{2\qgen{d}}\otimes q^{2\qgen{d}}\, .
\label{coproductpkd}
\end{align}

The subalgebra generated by $\{q^{\pm 2\qgen{D}},\qgen{P},\qgen{K}\}$ is (isomorphic to) the quantum universal enveloping algebra $\mathrm{U}_q(\mathfrak{sl}_2)$, whose center is generated by the Casimir element
\begin{equation}
	C = -\qgen{K}\qgen{P} + \frac{2-q^{1+2\qgen{D}} - q^{-1-2\qgen{D}}}{(q-q^{-1})^2}\, .
\end{equation}

The representations $\rho_{\Delta,s}$ we consider are labeled by two complex numbers $\Delta$ (the dimension, not to be confused with the coproduct) and $s$ (the evaluation parameter), and act on functions of a single variable $x\in\pm q^{2\mathbb{Z}}$. They are defined by
\begin{align}\label{representationdef}
	[\rho_{\Delta,s}(q^{2\qgen{D}})f](x) &= q^{-2\Delta}f(x/q^2)\, ,\nonumber\\
	[\rho_{\Delta,s}(\qgen{P})f](x) &= -q^{-2s-\Delta} D_{q^{-2}} f(x)\, ,\\
	[\rho_{\Delta,s}(\qgen{K})f](x) &= q^{\Delta+2s} x \frac{q^{2\Delta}f(xq^2) - q^{-2\Delta}f(x)}{q-q^{-1}}\, ,\nonumber
\end{align}
and 
\begin{equation}\label{evrep}
	\rho_{\Delta,s}(q^{2\qgen{d}}) = \rho_{\Delta,s}(q^{-2\qgen{D}})\, , \qquad \rho_{\Delta,s}(\qgen{p}) = q^{4s}\rho_{\Delta,s}(\qgen{P})\, , \qquad \rho_{\Delta,s}(\qgen{k}) = q^{-4s} \rho_{\Delta,s}(\qgen{K})\, .
\end{equation}
We require that $f(0)$ is uniquely defined as the finite limit
\begin{equation}\label{f(0)}
	f(0) = \lim_{N\to +\infty} f(q^{2N}) = \lim_{N\to +\infty} f(-q^{2N})\, .
\end{equation}
The eigenvalue of the $\mathrm{U}_q[\mathfrak{sl}_2]$ Casimir operator reads
\begin{equation}
	\rho_{\Delta,s}(C) = - \left(\frac{q^{\Delta - \frac{1}{2}} - q^{\frac{1}{2} - \Delta}}{q - q^{-1}}\right)^2\, .
\end{equation}

Integration by parts implies the following simple identities:
\begin{align}\label{IBPD}
	\int_{-\infty}^{+\infty} [\rho_{\Delta,s}(q^{2\qgen{D}})f](x) g(x) \dd_{q^2} x &= \int_{-\infty}^{+\infty} f(x)[\rho_{1-\Delta,s}(q^{-2\qgen{D}})g](x) \dd_{q^2} x\, ,\\
	\int_{-\infty}^{+\infty} [\rho_{\Delta,s}(\qgen{P})f](x) g(x) \dd_{q^2} x &= -\int_{-\infty}^{+\infty} f(x)[\rho_{1-\Delta,s-1/2}(q^{-2\qgen{D}}\qgen{P})g](x) \dd_{q^2} x\, , \label{IBPP}\\
	\int_{-\infty}^{+\infty} [\rho_{\Delta,s}(\qgen{K})f](x) g(x) \dd_{q^2} x &= -\int_{-\infty}^{+\infty} f(x)[\rho_{1-\Delta,s+1/2}(q^{2\qgen{D}}\qgen{K})g](x) \dd_{q^2} x\, . \label{IBPK}
\end{align}
Note that to prove these identities, one must use the property \eqref{f(0)}. They can be reinterpreted as saying that the bilinear form $(f,g) \mapsto \int f(x) g(x) \dd_{q^2}x$ is invariant under the representation $\rho_{\Delta,s}\otimes \rho_{1-\Delta,s+1/2}$. Indeed, replacing $g$ by $\rho_{1-\Delta,s}(q^{2\qgen{D}})g$ in the first two identities, and integrating by part the right-hand side of the third one to move the action of the dilatation operator from $g$ to $f$, they are rewritten as
\begin{align}
	\int_{-\infty}^{+\infty} [\rho_{\Delta,s}(q^{2\qgen{D}})f](x) [\rho_{1-\Delta,s+1/2}(q^{2\qgen{D}})g](x) \dd_{q^2} x &= \int_{-\infty}^{+\infty} f(x)g(x) \dd_{q^2} x\, ,\\
	\int_{-\infty}^{+\infty} \Big([\rho_{\Delta,s}(\qgen{P})f] [\rho_{1-\Delta,s}(q^{2\qgen{D}})g] + f[\rho_{1-\Delta,s+1/2}(\qgen{P})g] \Big)(x)\dd_{q^2} x &= 0\, ,\\
	\int_{-\infty}^{+\infty} \Big([\rho_{\Delta,s}(\qgen{K})f] g + [\rho_{\Delta,s}(q^{-2\qgen{D}})f] [\rho_{1-\Delta,s+1/2}(\qgen{K})g] \Big)(x)\dd_{q^2} x &= 0\, ,
\end{align}
where we also simplified the second identity using
\begin{equation}\label{Pidentity}
	\rho_{1-\Delta,s-1/2}(q^{-2\qgen{D}}\qgen{P}q^{2\qgen{D}}) = q^{-2}\rho_{1-\Delta,s-1/2}(\qgen{P}) = \rho_{1-\Delta,s+1/2}(\qgen{P})\, .
\end{equation}
Checking it for the generators $q^{\pm 2\qgen{d}},\qgen{p}$, and $\qgen{k}$ is then immediate because we consider evaluation representations, cf.~\eqref{evrep}.

\section{Proof for Star-Triangle Relation}

A direct computation shows that the three-point integral
\begin{equation}
	I(x_1,x_2,x_3)=\sum_{z\in \pm q^{2\mathbb{Z}}} S(z) \prod_{i=1}^3 W_{a_i}(z,x_i)
\end{equation}
is $\mathrm{U}_q[\widehat{\alg{sl}_2}]$-invariant when $a_1+a_2+a_3=1$ and $x_i\in\pm q^{2\mathbb{Z}}$, for the following choice of representation parameters:
\begin{equation}
	(\Delta_1,s_1) = (a_1,\sfrac{a_2+a_3}{2})\, ,\quad (\Delta_2,s_2) = (a_1,\sfrac{a_3-a_1}{2})\, ,\quad (\Delta_3,s_3) = (a_3,-\sfrac{a_1+a_2}{2})\, .
\end{equation}
This implies notably the following $q^2$-difference equations:
\begin{align}
	q^{-2\qgen{D}} I&= I \quad \Leftrightarrow \quad I(q^2 x_1,q^2 x_2,q^2 x_3) = q^{-2} I(x_1,x_2,x_3)\,,\\
    \qgen{P} I &=0 \quad \Leftrightarrow \quad \Big(q^{-a_1-a_2}D_{q^{-2},1}q^{2\qgen{D}_2+2\qgen{D}_3} + q^{a_1-a_2}D_{q^{-2},2}q^{2\qgen{D}_3} + q^{a_1+a_2}D_{q^{-2},3}\Big)I=0\,,\\
    \qgen{K} I &=0 \quad \Leftrightarrow \quad \Big(q^{a_1+a_2} \widetilde{D}^{(a_1)}_{q^2,1} + q^{a_2-a_1} q^{-2\qgen{D}_1} \widetilde{D}^{(a_2)}_{q^2,2} + q^{-a_1-a_2} q^{-2\qgen{D}_1-2\qgen{D}_2} \widetilde{D}^{(a_3)}_{q^2,3} \Big)I=0\,.
\end{align}
Here, operators with subscript $i$ act on $x_i$ and we use the following q-derivatives:
\begin{equation}
	\mathrm{D}_q f(x) = \frac{f(x)-f(qx)}{(1-q)x}\, ,\qquad \widetilde{D}^{(a)}_{q^2}f (x) = x \frac{q^{2a}f(q^2 x) - q^{-2a} f(x)}{q-q^{-1}}\, .
\end{equation}

In order to solve these symmetry constraints, we assume $x_1>x_2>x_3>0$ and make the ansatz
\begin{equation}
    I=x_1^{-2a_1}x_2^{1-2a_2-2a_3}f_3(r_{21},r_{32})\, , 
    \qquad
    r_{ij}=\frac{x_i}{x_j}\,,
\end{equation}
with
\begin{equation}
    f_3(r_{21},r_{32}) = r_{21}^{\rho_1}r_{32}^{\rho_2}\sum_{m,n=0}^{\infty}d_{m,n}r_{21}^mr_{32}^n\, .
\end{equation}
Applying the symmetries to the above ansatz shows that there is a single solution $(\rho_1,\rho_2)=(0,0)$ for the indicials. With these indicials, we find the the following kinematic dependence:
\begin{equation}
    I(x_1,x_2,x_3)= c\, \boltz_{\tilde{a}_1}(x_2,x_3) \boltz_{\tilde{a}_2}(x_3,x_1) \boltz_{\tilde{a}_3}(x_1,x_2)\,.
\end{equation}
Note that the observation that three-point functions are completely fixed by $\mathrm{U}_q[\alg{sl}_2]$ invariance was already stated in~\cite{Bernard:1989jq}. To compute the coefficient $c$, we take the limit $|x_1|\to\infty$ (assuming $\Re (a_2+a_3)>1/2$). The integral $I$ then reduces to a known q-integral \cite{Askey:1981} and we can write $c$ as the value given in the star-triangle relation \eqref{eq:LetterStarTriangleRelation} of the main text using the fact that the points are on the $q^2$-lattice.

\section{Root-of-Unity Limit 1 ($q\to \exp(\ii\pi/N), x_j\; \text{fixed}$)}
In order to take the limit $q\to \exp(\ii{\pi}/{N})$, first write $q=\exp(-\hbar+\ii\alpha)$ with $\alpha\in \mathbb{R}$; note that later we will take $\alpha=\pi/N$. For $|r|<1$, one can expand
\begin{equation}
\label{eq:propexpsin}
    \ln\frac{(q^{1+2a} r;q^2)_{\infty}}{(q^{1-2a} r;q^2)_{\infty}}=\sum_{l=1}^{\infty}\frac{r^l}{l}\frac{\sinh(2al(\hbar-i\alpha))}{\sinh(l(\hbar-i\alpha))}
    =\frac{1}{\hbar}\sum_{l=1}^{\infty}\frac{r^l}{l^2}h_{-1,l}+\order{\hbar^0}.
\end{equation}
where $h_{-1,l}$ can be nonzero only for rational $\alpha/\pi$, namely
\begin{equation}
    h_{-1,l}
    =\begin{cases}
        0 & \text{if }\quad \frac{l\alpha}{\pi}\notin \mathbb{Z}, \\
        -\ii(-1)^n\sin(2al\alpha) & \text{if } \quad \frac{l\alpha}{\pi}\in\mathbb{Z}\,.
    \end{cases}
\end{equation}
Note that for $\alpha =\pi/N$ with $N\in \mathbb{Z}^*$, only terms of the form $h_{-1,nN}$ with $n\geqslant 1$ survive.
In this case, the coefficient of $1/\hbar$ in \eqref{eq:propexpsin} is
\begin{equation}
    C_{-1}^{(a)}\brk*{r,\frac{\pi}{N}} = \sum_{l=1}^{\infty}\frac{r^l}{l^2}h_{-1,l} = \frac{-\ii}{N^2}\sum_{n=1}^{\infty}\frac{(-r^{N})^n}{n^2}\sin(2\pi a n)=\frac{-\ii}{2N^2}\big[A(\vartheta|\rho)+\vartheta\rho-2\Im\Li_2(-e^{\ii\vartheta})\big]\,,
\end{equation}
where $\rho=N\ln|r|$, $\theta=2\pi a$,
\begin{equation}
    A(\vartheta|\rho)=\frac{1}{i}\int_0^\rho\ln \brk*{\frac{1+e^{v+\ii\vartheta}}{e^v+e^{\ii\vartheta}}}\dd v\, ,
\end{equation}
and
\begin{equation}
    \vartheta=
    \begin{cases}
    \theta & \text{if } r^N>0\,, \\
    \theta-\pi & \text{if } r^N<0\, .
    \end{cases}
\end{equation}
Now consider the Jackson integral; in the $\hbar\to 0$ limit it becomes
\begin{equation}
    \int_{-\infty}^{+\infty} F(x)\, \mathrm{d}_{q^2}x = \frac{1-\omega e^{-2\hbar}}{2\hbar N}\sum_{s=0}^{N-1}\sum_{l\in\mathbb{Z}}\omega^{s(l+1)}\int_{-\infty}^{+\infty} e^{\ii\pi l\ln|x|/(N\hbar)}F(\omega^s x)\, \dd x\,,
\end{equation}
where $\omega=e^{2\ii\pi/N}$. Hence, in the $\hbar\to 0$ limit we have
\begin{equation}
    \sum_{z\in \pm q^{2\mathbb{Z}}} n_{q^2} S(z) \prod_{i=1}^m w^{+}_{a_i}(z,x_i)=\frac{1-\omega e^{-2\hbar}}{2\hbar N} \prod_{i=1}^m |x_i|^{-2a_i}\sum_{s=0}^{N-1}\sum_{l\in\mathbb{Z}}\omega^{s(l+1)}\int_{-\infty}^{+\infty}\mathrm{d}z e^{\ii S_{l,m}(z)/\hbar+\Order{1}}\,,
\end{equation}
where
\begin{equation}
    S_{l,m}(z)=\frac{\pi l}{N}\ln|z|+\sum_{i=1}^m \bigg[\frac{2\pi}{N}a_i\ln|x_i|-\ii C_{-1}^{(a_i)}\brk*{\frac{\omega^s z}{x_i},\frac{\pi}{N}}\bigg]\,.
\end{equation}
Since $\exp(\ii S_l(z)/\hbar)$ strongly oscillating for $\hbar\to 0$, contributions cancel whenever $\mathrm{d}S_l/\mathrm{d}\ln |z|\neq 0$. So the main contribution comes from the stationary point of phase, i.e.\ from the solution of
\begin{equation}{\label{eq:Stationary_Phase_Eq}}
    \frac{\mathrm{d}S_l(z)}{\mathrm{d}\ln |z|}=\frac{1}{N}\bigg[\pi l+\sum_{i=1}^m \operatorname{arg}\big(1+\sfrac{z^N}{x_i^N}e^{i\theta_i}\big)\bigg]\stackrel{!}{=}0\,.
\end{equation}
For even $N$, with $0<a_i<1/2$, $\sum_{i=1}^m a_i=1$ and $z^N/x_i^N>0$, we have $0<\half \sum_{i=1}^m \operatorname{arg}\big(1+z^Ne^{\ii\theta_i}/x_i^N\big)<\pi$, thus \eqref{eq:Stationary_Phase_Eq} only has a solution for $l=-1$ and we get
\begin{equation}
    \sum_{i=1}^m \operatorname{arg}\big(1+\sfrac{z^N}{x_i^N}e^{\ii\theta_i}\big)=\pi\,.
\end{equation}
Equivalently, with $\rho_z=N\ln|z|$, $\rho_i=N\ln|x_i|$ and
\begin{equation}
    f_{\theta}(\rho)=\frac{1+e^{\rho+\ii\theta}}{e^{\rho}+e^{\ii\theta}}\,,
\end{equation}
one can find that 
\begin{equation}
    \prod_{i=1}^m f_{\theta_i}(\rho_z-\rho_i)=\exp\bigg[\ii\sum_{j=1}^m2\operatorname{arg}\big(1+\sfrac{z^N}{x_i^N}e^{\ii\theta_i}\big)-2\ii\pi\bigg]=1\,.
\end{equation}

Now the star-triangle relation, after solving \eqref{eq:Stationary_Phase_Eq} for even $N$ and performing the stationary point integration, simplifies to 
\begin{equation}
    \sum_{i=1}^3 A(\theta_i|\rho_z-\rho_i)=A(\pi-\theta_1|\rho_2-\rho_3)+A(\pi-\theta_2|\rho_3-\rho_1)+A(\pi-\theta_3|\rho_1-\rho_2)\,,
\end{equation}
where 
\begin{equation}
    \rho_z=\ln\brk*{\frac{e^{\rho_2+\rho_3}\sin(\theta_1)+e^{\rho_3+\rho_1}\sin(\theta_2)+e^{\rho_1+\rho_2}\sin(\theta_3)}{e^{\rho_1}\sin(\theta_1)+e^{\rho_2}\sin(\theta_2)+e^{\rho_3}\sin(\theta_3)}}\,,
\end{equation}
or equivalently
\begin{equation}
    z^N=\frac{x_2^N x_3^N\sin(2\pi a_1)+x_3^N x_1^N\sin(2\pi a_2)+x_1^N x_2^N\sin(2\pi a_3)}{x_1^N\sin(2\pi a_1)+x_2^N\sin(2\pi a_2)+x_3^N\sin(2\pi a_3)}\,.
\end{equation}

\section{Root-of-Unity Limit 2 ($q\to \exp(\ii\pi/N), m_j\; \text{fixed}$)}

Let us first state the asymptotic behaviour of the q-Pochhammer symbol as $q\to 1^-$: one has
\begin{equation}
	(\ee^{-\alpha \hbar}; \ee^{-\beta \hbar})_{\infty} = \frac{\sqrt{2\pi}}{\Gamma(\sfrac{\alpha}{\beta})} (\beta\hbar)^{\frac{\beta-2\alpha}{2\beta}} \exp\!\bigg(\!-\frac{\pi^2}{6\beta\hbar} + \frac{\hbar}{4} \Big[\frac{\alpha^2}{\beta}-\alpha+\frac{\beta}{6}\Big] + \Order{\hbar^2}\! \bigg)\, ,
\end{equation}
when $\hbar\to 0^+$, $\beta>0$. We also need
\begin{equation}
	(r\ee^{-\alpha \hbar}; \ee^{-\beta \hbar})_{\infty} = (1-r)^{\frac{\beta-2\alpha}{2\beta}} \exp\!\bigg(\!-\frac{\Li_2(r)}{\beta\hbar} - \frac{\hbar\, r}{2(1-r)} \Big[\frac{\alpha^2}{\beta}-\alpha+\frac{\beta}{6}\Big] + \Order{\hbar^2}\! \bigg)\, ,
\end{equation}
when $r\neq 1$. Then, using the simple observation
\begin{equation}
	(x;q)_\infty = \prod_{k=0}^{N-1} (xq^k;q^N)_\infty\, ,
\end{equation}
for any positive integer $N$, we can compute the asymptotic behaviour of the the q-Pochhammer symbol as q tends to a root of unity. It reads
\begin{multline}\label{qPocasymptotic}
	(r \ee^{-\alpha \hbar}; \ee^{\frac{2\ii\pi}{N}-\beta \hbar})_{\infty} = \exp\!\bigg(\!-\frac{\Li_2(r^N)}{\beta N^2\hbar} + \sum_{k=0}^{N-1} \frac{\beta N-2(\alpha+\beta k)}{2\beta N}\ln(1-r\ee^{\frac{2\ii k\pi}{N}})\\
	+ \sum_{k=0}^{N-1} \frac{\hbar\, r\,\ee^{\frac{2\ii k\pi}{N}}}{2(1-r\ee^{\frac{2\ii k\pi}{N}})} \Big[\alpha+\beta k-\frac{(\alpha+\beta k)^2}{\beta N}-\frac{\beta N}{6}\Big] + \Order{\hbar^2}\! \bigg)\, ,
\end{multline}
where $r^N\neq 1$.

We now rewrite our star-triangle relation as
\begin{equation}\label{startrianglerootunity}
	\sum_{\substack{\sigma_0=\pm 1 \\ m_0\in\mathbb{Z}}} \prod_{i=1}^3 W_{a_i}(\sigma_0 q^{2m_0},x_i) = 2\frac{(q^4;q^4)_\infty}{(q^2;q^4)_\infty} \prod_{i=1}^3 \frac{(-q^{2a_i};q^2)_\infty (q^{2-2a_i};q^2)_\infty}{(-q^{1-2a_i};q^2)_\infty (q^{1+2a_i};q^2)_\infty} W_{\tilde{a}_1}(x_2,x_3) W_{\tilde{a}_2}(x_3,x_1) W_{\tilde{a}_3}(x_1,x_2)\, ,
\end{equation}
where
\begin{equation}
	W_a(\sigma q^{2m},\tau q^{2n}) = q^{2a(m-n)} \frac{(q^{1-2a};q^2)_{\infty}\,(\sigma \tau q^{1+2(a+m-n)};q^2)_{\infty}}{(q^{1+2a};q^2)_{\infty}\, (\sigma \tau q^{1+2(m-n-a)};q^2)_{\infty}} \, .
\end{equation}
In the following we will assume that all three external points are of the form $x_i = \sigma q^{2n_i}$ for some common sign $\sigma$. The rescaling of the weights thus makes the root-of-unity limit more transparent since, letting $q=\exp(\ii\frac{\pi}{N}-\hbar)$ with $N\in\mathbb{N}^*$, we get
\begin{equation}
	W_a(\sigma q^{2m},\sigma q^{2n}) = \prod_{k=1}^{|m-n|}\frac{\sin((\frac{\pi}{N}+\ii\hbar)(k-\frac{1}{2}-a))}{\sin((\frac{\pi}{N}+\ii\hbar)(k-\frac{1}{2}+a))} \sim w^{\text{FZ}}_a(m-n)\, ,\qquad \hbar \to 0^+\, ,
\end{equation}
where the Fateev--Zamolodchikov weights $w^{\text{FZ}}$ were defined in \eqref{FZweights}. Then, a slightly tedious computation, using notably \eqref{qPocasymptotic}, shows that the right-hand side of the star-triangle relation \eqref{startrianglerootunity} behaves as
\begin{equation}\label{RHSasymptotic}
	\text{RHS}\sim \frac{2^{\frac{1+(-1)^N}{2}}\ee^{\ii\frac{\pi}{4}} \sqrt{\pi}}{\sqrt{N\hbar}\prod_{i=1}^{3} \sqrt{\tan(\pi a_i)}} \prod_{i=1}^{3} \frac{g_N(\tilde{a}_i)}{g_N(a_i)} w^{\text{FZ}}_{\tilde{a}_1}(n_2-n_3)  w^{\text{FZ}}_{\tilde{a}_2}(n_3-n_1)  w^{\text{FZ}}_{\tilde{a}_3}(n_1-n_2)\, ,
\end{equation}
where
\begin{equation}
	g_N(a) = \prod_{k=1}^{\lfloor N/2\rfloor} \sin(\frac{\pi}{N}\Big[k-\frac{1}{2}+a_j\Big])\, .
\end{equation}

To compute the asymptotic behaviour of the sum in \eqref{startrianglerootunity}, we need a better approximation of the weights. For $m_0 = pN + m$ with $p\in\mathbb{Z}$ and $m\in\{0,\dots, N-1\}$, we compute
\begin{equation}\label{waasymptotic}
	W_a(\sigma q^{2m_0},\sigma q^{2n}) = w^{\text{FZ}}_a(m-n) \exp\!\bigg(\!\ii\hbar p^2 N^2 \tan(\pi a) + \Order{\hbar p,\hbar}\!\bigg)\, ,
\end{equation}
as $\hbar p^2$ goes to $0$, and where
we used the identity
\begin{equation}
	\sum_{k=1}^{N} \cot(\frac{\pi}{N}\Big[k - \frac{1}{2} - a\Big]) = N\tan(\pi a)\, .
\end{equation}
Let us now return to the star-triangle relation: we first consider the terms with $\sigma_0 = \sigma$. We claim that the approximation \eqref{waasymptotic} allows us to write
\begin{equation}\label{LHSasymptinterm}
	\sum_{m_0\in\mathbb{Z}} \prod_{i=1}^3 W_{a_i}(\sigma q^{2m_0},x_i) \sim \sum_{m=0}^{N-1}\prod_{i=1}^3 w^{\text{FZ}}_{a_i}(m-n_i) \int \ee^{\ii\hbar p^2 N^2  \sum_{i=1}^3\tan(\pi a_i)} \dd p\, ,
\end{equation}
as $\hbar \to 0^+$. Note that equation \eqref{waasymptotic} is only a valid approximation for $\hbar p^2\ll 1$. A rigorous proof of \eqref{LHSasymptinterm} would require us to study the behaviour of the summand for larger $\hbar p$ and show that it does not affect the leading behaviour of the sum as $\hbar$ goes to $0$. Computing the integral, we get
\begin{equation}
	\sum_{m_0\in\mathbb{Z}} \prod_{i=1}^3 W_{a_i}(\sigma q^{2m_0},x_i) \sim \frac{\ee^{\ii\frac{\pi}{4}}}{N} \sqrt{\frac{\pi}{\hbar\sum_{i=1}^3 \tan(\pi a_i)}} \sum_{m=0}^{N-1}\prod_{i=1}^3 w^{\text{FZ}}_{a_i}(m-n_i)\,.
\end{equation}
The other half of the initial sum, i.e.\ the terms with  $\sigma_0 = -\sigma$, contributes to this order only if $N$ is even, when we have
\begin{equation}
	W_a(-\sigma q^{2m},\sigma q^{2n})  \sim w^{\text{FZ}}_a(\sfrac{N}{2}+m-n)\, ,\qquad \hbar \to 0^+\, .
\end{equation}
And since the Fateev-Zamolodchikov weights are $N$-periodic, the contribution is exactly the same as from the first half of the initial sum. For odd $N$, we have instead
\begin{equation}
	\frac{W_a(\sigma q^{2m_0},\sigma q^{2n})}{W_a(\sigma q^{2m},\sigma q^{2n})} = (-1)^p \exp\!\bigg(\!\ii\hbar p^2 N^2 \cot(\pi a) + \Order{\hbar p,\hbar}\!\bigg)\, ,
\end{equation}
where $m_0 = pN + m$ as above. The sign $(-1)^p$ ensures that the sum over $m_0$ remains bounded as $\hbar$ goes to $0$. This means that the left-hand side of the star-triangle relation behaves as
\begin{equation}\label{LHSasymptotic}
	\text{LHS}\sim \frac{2^{\frac{1+(-1)^N}{2}}\ee^{\ii\frac{\pi}{4}} \sqrt{\pi}}{N\sqrt{\hbar}\prod_{i=1}^{3} \sqrt{\tan(\pi a_i)}} \sum_{m=0}^{N-1}\prod_{i=1}^3 w^{\text{FZ}}_{a_i}(m-n_i)\,,
\end{equation}
where we also used that
\begin{equation}
	\tan(\pi a_1) + \tan(\pi a_2) + \tan(\pi a_3) = \tan(\pi a_1) \tan(\pi a_2) \tan(\pi a_3)\, ,
\end{equation}
because $a_1+a_2+a_3 = 1$. Equating \eqref{RHSasymptotic} and \eqref{LHSasymptotic}, we recover the star-triangle relation for the Fateev--Zamolodchikov model.

\section{Symmetries of the R-Matrix}

We recall that the kernels of the R-matrices are
\begin{equation}
	\Rmat^\sigma_u\big(\substack{x_1,x_2\\ x_3,x_4}\big) = A^\sigma_{\tilde{b}} A^\sigma_{\tilde{d}}\, w^\sigma_{a}(x_1,x_2) w^\sigma_{b}(x_3,x_2) w^\sigma_{c}(x_3,x_4) w^\sigma_d(x_1,x_4)\, ,
\end{equation}
where we renamed the points $(y_1,y_2)$ as $(x_3,x_4)$ for convenience. We checked that this function is invariant under the action of $\mathrm{U}_q(\widehat{\mathfrak{sl}_2})$ for the tensor product of four representations of the type \eqref{representationdef}-\eqref{evrep}, with the following assignment for the labels: the dimensions at site 1 and 2 are $\Delta_1$ and $\Delta_2$ respectively, and the other labels are
\begin{equation}\label{Deltaands}
	s_1-s_2 = -u+\sfrac{\sigma-1}{4}\, ,\quad (\Delta_3,s_3) = (1-\Delta_1,s_1-\sfrac{1}{2})\, ,\quad (\Delta_4,s_4) = (1-\Delta_2,s_2-\sfrac{1}{2})\, .
\end{equation}
Abbreviating $\rho_{\Delta_i,s_i}(\qgen{J}) = \qgen{J}_i$ for $\qgen{J}\in \mathrm{U}_q(\widehat{\mathfrak{sl}_2})$, this  means that
\begin{equation}
	q^{2(\qgen{D}_1+\qgen{D}_2+\qgen{D}_3+\qgen{D}_4)} \Rmat^\sigma_u = \Rmat^\sigma_u\, ,
\end{equation}
which is a trivial consequence of the fact that $2(a+b+c+d) = \Delta_1+\Delta_2+\Delta_3+\Delta_4$, and
\begin{align}\label{invkernelP}
	\Big(\qgen{P}_1 q^{2(\qgen{D}_2+\qgen{D}_3+\qgen{D}_4)} + \qgen{P}_2 q^{2(\qgen{D}_3+\qgen{D}_4)} + \qgen{P}_3 q^{2\qgen{D}_4} + \qgen{P}_4\Big)\Rmat^\sigma_u &= 0\, ,\\
	\Big(\qgen{K}_1 + q^{-2\qgen{D}_1}\qgen{K}_2  + q^{-2(\qgen{D}_1+\qgen{D}_2)}\qgen{K}_3 + q^{-2(\qgen{D}_1+\qgen{D}_2+\qgen{D}_3)}\qgen{K}_4\Big)\Rmat^\sigma_u &= 0\, ,\\
	\Big(q^{4s_1}\qgen{P}_1 + q^{2(\qgen{D}_1+2s_2)}\qgen{P}_2  + q^{2(\qgen{D}_1+\qgen{D}_2+2s_3)}\qgen{P}_3 + q^{2(\qgen{D}_1+\qgen{D}_2+\qgen{D}_3+2s_4)}\qgen{P}_4\Big)\Rmat^\sigma_u &= 0\, ,\\
	\Big(q^{-2(2s_1+\qgen{D}_2+\qgen{D}_3+\qgen{D}_4)} \qgen{K}_1 + q^{-2(2s_2+\qgen{D}_3+\qgen{D}_4)}\qgen{K}_2 + q^{-2(2s_3+\qgen{D}_4)}\qgen{K}_3  + q^{-4s_4}\qgen{K}_4\Big)\Rmat^\sigma_u &= 0\, .
\end{align}

In terms of the operator $\Rmat^\sigma_{12}(u)$, the previous relations become
\begin{equation}
	q^{2(\qgen{D}_1+\qgen{D}_2)}\Rmat^\sigma_{12}(u) = \Rmat^\sigma_{12}(u) q^{2(\qgen{D}_1+\qgen{D}_2)}
\end{equation}
and
\begin{align}\label{invopP}
	\Big(q^{2\qgen{D}_2} \qgen{P}_1 + \qgen{P}_2\Big) \Rmat^\sigma_{12}(u) &= \Rmat^\sigma_{12}(u) \Big(\qgen{P}_1 +  q^{2\qgen{D}_1}\qgen{P}_2\Big)\, ,\\
	\Big(\qgen{K}_1 + q^{-2\qgen{D}_1}\qgen{K}_2\Big) \Rmat^\sigma_{12}(u) &= \Rmat^\sigma_{12}(u) \Big(q^{-2\qgen{D}_2}\qgen{K}_1 +  \qgen{K}_2\Big)\, ,\\
	\Big(q^{4s_1}\qgen{P}_1 + q^{2(\qgen{D}_1+2s_2)} \qgen{P}_2\Big) \Rmat^\sigma_{12}(u) &= \Rmat^\sigma_{12}(u) \Big(q^{2(2s_1+\qgen{D}_2)} \qgen{P}_1 +  q^{4s_2}\qgen{P}_2\Big)\, ,\\
	\Big(q^{-2(2s_1+\qgen{D}_2)} \qgen{K}_1 + q^{-4s_2}\qgen{K}_2\Big) \Rmat^\sigma_{12}(u) &= \Rmat^\sigma_{12}(u) \Big(q^{-4s_1}\qgen{K}_1 +  q^{-2(\qgen{D}_1+2s_2)}\qgen{K}_2\Big)\, .
\end{align}
These last five relations are collectively rewritten as
\begin{equation}
	\rho_{\Delta_1,s_1}\otimes \rho_{\Delta_2,s_2}(\Delta(\qgen{J})) \Rmat^\sigma_{12}(u) = \Rmat^\sigma_{12}(u) \rho_{\Delta_1,s_1}\otimes \rho_{\Delta_2,s_2}(\Delta^{\text{op}}(\qgen{J}))\, ,\qquad \qgen{J}\in \mathrm{U}_q(\widehat{\mathfrak{sl}_2})\, ,
\end{equation}
where the opposite coproduct $\Delta^{\text{op}}$ is obtained from the coproduct $\Delta$, defined in \eqref{coproductPKD} and \eqref{coproductpkd}, by exchanging the factors.

In order to show the equivalence between the invariance of the kernel and the operator, it suffices to use the integration-by-part identities \eqref{IBPD}, \eqref{IBPP}, and \eqref{IBPK}. For example, we can first multiply \eqref{invkernelP} from the left by $q^{-2(\qgen{D}_3+\qgen{D}_4)}$ and then use \eqref{IBPD} and \eqref{IBPP} to rewrite the last two terms: integrating these two terms against a test function $f(x_3,x_4)$, we get
\begin{multline}
	\int \Big[\rho_{\Delta_3,s_3}\otimes \rho_{\Delta_4,s_4}(q^{-2\qgen{D}}\qgen{P}\otimes \idop + q^{-2\qgen{D}}\otimes q^{-2\qgen{D}}\qgen{P}) \Rmat^\sigma_u\Big]\big(\substack{x_1,x_2\\ x_3,x_4}\big) f(x_3,x_4)\, \dd_{q^2}x_3 \, \dd_{q^2}x_4\\
	= - \int \Rmat^\sigma_u\big(\substack{x_1,x_2\\ x_3,x_4}\big) \Big[\rho_{1-\Delta_3,s_3-1/2}\otimes \rho_{1-\Delta_4,s_4-1/2}(q^{-2\qgen{D}}\qgen{P}q^{2\qgen{D}}\otimes \idop + q^{2\qgen{D}}\otimes q^{-2\qgen{D}}\qgen{P}q^{2\qgen{D}}) f \Big](x_3,x_4)\, \dd_{q^2}x_3 \, \dd_{q^2}x_4\\
	= - \int \Rmat^\sigma_u\big(\substack{x_1,x_2\\ x_3,x_4}\big) \Big[\rho_{\Delta_1,s_1}\otimes \rho_{\Delta_2,s_2}(\qgen{P}\otimes \idop + q^{2\qgen{D}}\otimes \qgen{P}) f \Big](x_3,x_4)\, \dd_{q^2}x_3 \, \dd_{q^2}x_4\, .
\end{multline}
where we used \eqref{Pidentity} and the relation \eqref{Deltaands} between representation parameters for the last step. We now recognise this as the right-hand side of \eqref{invopP} acting on $f$.

 
\end{document}